\documentclass[trackchanges, twocolumn]{aastex701}

\usepackage{booktabs} 

\usepackage{newtxtext,newtxmath}
\usepackage[T1]{fontenc}
\usepackage[normalem]{ulem}
\usepackage{xcolor}
\usepackage{graphicx}
\usepackage{amsmath}
\usepackage{xspace}
\usepackage{listings}
\usepackage{lipsum}
\usepackage{threeparttable}
\usepackage[all]{hypcap}
\usepackage{comment}
\definecolor{palered}{RGB}{255,200,200}
\usepackage{enumitem}

\begin{document}

\title{Luminous red novae: outer lobe overflow and the uncertainty in progenitor masses}

\author[orcid=0000-0001-6251-5315,gname=Natalia,sname=Ivanova]{Natalia Ivanova}
\affiliation{Department of Physics, University of Alberta, Edmonton, T6G 2E7, Alberta, Canada}
\email{nata.ivanova@ualberta.ca}

\author[orcid=0009-0004-6094-879X,gname=Divjot Singh,sname=Sachdeva]{Divjot Sachdeva}
\affiliation{Department of Physics, University of Alberta, Edmonton, T6G 2E7, Alberta, Canada}
\email{dssachde@ualberta.ca}
\affiliation{Department of Physics and Astronomy, University of Waterloo, 200 University Avenue West, Waterloo, Ontario N2L 3G1, Canada}

\begin{abstract}
The masses of luminous red nova progenitors are inferred from
archival photometry, and yellow supergiant progenitors are commonly
interpreted as donors that have faded on the way to a delayed dynamical
instability. We follow donors of 1 to $40\,M_\odot$ at mass ratios of
4, 6, and 10, including mass and angular momentum loss through
$L_2$, until they reach the outer lobe at $L_3$ or the mass
transfer rate runs away.
Massive extended donors reach $L_3$ and hardly change.
Only such donors match the four most luminous yellow supergiant
progenitors, for which the fading interpretation fails within our grid.
Lower mass giants reach $L_3$ but brighten, mostly in the last
year, and resemble stars up to three times as massive.
Compact donors run away first, fade, and resemble stars of one half
to one third of their mass.
The same position is thus reached by donors with masses differing
by up to a factor of five.
The interval between the archival image and the outburst reduces
this ambiguity.
The images of the giants predate their brightening, excluding
the brightened donors and sometimes favouring substantially
more massive donors that have faded.
Donors that reach $L_3$ can account for every matched progenitor.
Outflows through $L_2$ last years to centuries and may shape the
precursors.
Their emission can outshine faded donors, potentially biasing the
identified progenitors towards donors that reach $L_3$.
Progenitors are expected to avoid the hot, luminous part of the
HR diagram.
\end{abstract}


\section{Introduction}
\label{sec:intro}

Luminous red novae (LRNe) are the transients of stellar mergers and common envelope ejections \citep{SokerTylenda2003,Tylenda2011,Ivanova2013_LRN,Pastorello2019}. Fifteen extragalactic events now have archival progenitor detections \citep{KaminskiBlagorodnova2026}. Most of these progenitors are yellow supergiants, with a few lower mass objects such as the K supergiant progenitor of AT2020hat and the AGB progenitor of AT2025abao \citep{KaminskiBlagorodnova2026}. Their observed temperatures and luminosities provide the main constraints on the progenitor binaries, but their interpretation depends on the assumed evolutionary state of the donor at the time of the archival observation.

Progenitor masses have been estimated by placing the archival sources on single star evolutionary tracks \citep{Blagorodnova2017,Macleod2017,Pastorello2021b,Cai2022} and, more recently, by matching them to binary evolution models \citep{Blagorodnova2021,Wavasseur2026,Temmink2025b}. In these binary models, the donor fills its Roche lobe in the Hertzsprung gap and transfers mass for several hundred years, with the rate rising on its thermal timescale until a delayed dynamical instability develops \citep{HjellmingWebbink1987,Ge2010}. At mass transfer rates above $\sim 10^{-3}\,M_\odot\,{\rm yr}^{-1}$, the donor luminosity drops well below its equilibrium value. The archival source is therefore interpreted as a donor already undergoing rapid mass transfer, raising the inferred progenitor mass for AT2018bwo from about $11\,M_\odot$ based on single star tracks to $12$-$16\,M_\odot$ in binary models \citep{Blagorodnova2021}. This interpretation has become common in models of yellow supergiant LRN progenitors \citep{KaminskiBlagorodnova2026}.

Published progenitor models generally use \textsc{MESA} or similar codes \citep[e.g.][]{Blagorodnova2021,Temmink2023}, with mass transfer rates calculated using the prescriptions of \citet{Ritter1988} and \citet{KolbRitter1990}. These prescriptions use an isothermal stream for atmospheric overflow and an adiabatic stream for optically thick transfer. Both rely on a second order Taylor expansion of the potential around $L_1$. This expansion is accurate only very close to $L_1$, whereas the mass transfer rate requires integrating the stream across the $L_1$ plane. At high transfer rates, the stream extends into regions where this approximation is no longer valid. We use instead the Rapid Unified Mass Transfer method \citep[RUMT,][]{Ivanova2024}, in which the donor is evolved in the binary equipotentials \citep{PourmandIvanova2023} and the mass transfer rate is calculated self consistently from the stream and atmospheric structure built on those equipotentials. RUMT remains applicable at the very high transfer rates where the approximations of \citet{KolbRitter1990} break down.

In this work, we follow Roche lobe overflow with RUMT for donors chosen to cover the region of the HR diagram occupied by observed LRN
progenitors. 
We consider companions with mass ratios within the range of published
progenitor models \citep{Blagorodnova2021,Macleod2017}, and calculate
both conservative and non-conservative mass transfer. In both cases we
include the loss of mass and angular momentum through $L_2$, and follow the first mass
transfer episode beyond the $L_2$ equipotential, until the donor
surface reaches the equipotential through $L_3$ or a dynamical
instability develops.
We ask whether either instability outcome is reached and, if so, which occurs first and how long after the onset of RLOF.
We also ask how much mass is transferred and how far the donor moves in the HR diagram during the first mass transfer episode, and what this implies for the masses inferred from archival detections. 
Section~\ref{sec:methods} describes the calculations, Sect.~\ref{sec:results} the outcomes across the
grid and the comparison with observed progenitors and earlier models, and Sect.~\ref{sec:conclusion} the
conclusions.

\begin{deluxetable*}{llllllll}
\tabletypesize{\scriptsize}
\tablewidth{\textwidth}
\setlength{\tabcolsep}{3pt}
\tablecaption{LRN progenitors with archival detections used for comparison
with the present grid.
\label{tab:lrn_progenitors}}
\tablehead{
\colhead{Event} &
\colhead{$T_{\rm eff}$ (K)} &
\colhead{$L$ ($L_\odot$)} &
\colhead{$R$ ($R_\odot$)} &
\colhead{Epoch (yr)} &
\colhead{$M_1$ ($M_\odot$) from tracks} &
\colhead{Binary and other constraints} &
\colhead{Ref.}
}
\startdata
M31LRN 2015 &
$5250\pm1250$\tablenotemark{a} &
$\sim400$-$800$\tablenotemark{a} &
$30$-$40$ &
10.5 &
$3$-$5.5$ (single, $Z=0.02$) [2] &
$M_2=0.1$-$0.6$ (Darwin interpretation) [2] &
1-3,18 \\
 & & & & &
$6$-$10$ (binary) [18] &
$\sim0.01$ and $\sim0.3\,M_\odot$ ejecta components (model) [2] &
 \\
 & & & & &
 &
precursor $\sim2$ yr [3] &
 \\
M101 OT2015-1 &
$6600\pm300$ &
$(8.8\pm0.8)\times10^4$ &
$220\pm13$ &
15-8 &
$18\pm1$ (single, solar $Z$) &
precursor $5.5$ yr &
4 \\
AT2018bwo &
$6280^{+343}_{-300}$ &
$(1.82^{+0.13}_{-0.08})\times10^4$ &
$114^{+6}_{-9}$ &
14, 10.4 &
$11.0^{+0.6}_{-0.2}$ (single) &
MESA models: $q=5$ (3.5 for $16\,M_\odot$) &
5 \\
 & & & & &
$12$-$16$ (binary), $Z=0.0068$ &
$12$-$14\,M_\odot$ fit for $q=3.5$-10 &
 \\
 & & & & &
 &
$0.15$-$0.5\,M_\odot$ dynamical ejecta &
 \\
 & & & & &
 &
$2.34^{+0.31}_{-0.27}\,M_\odot$ pre-existing wind (shock model, $t_{\rm run}=1000$ d) &
 \\
AT2021blu &
$6800\pm300$ &
$(4.1\pm0.6)\times10^4$ &
$144\pm14$ &
15-5 &
$14\pm1$ (single) [6] &
BPASS: $M_2$ poorly constrained, total mass 13-36 [6] &
6,7 \\
 & & & & &
$13$-$16$ (BPASS) [6] &
MESA: $q\gtrsim10$ [7] &
 \\
 & & & & &
$14\pm0.5$ (MESA) [7], $Z\simeq0.005$ &
modest variability 2006-2016 [6] &
 \\
AT2021biy &
$7615^{+121}_{-140}$\tablenotemark{b} &
$(1.34^{+0.03}_{-0.02})\times10^5$\tablenotemark{b} &
$210^{+6}_{-5}$ &
17.5 &
$17$-$24$ (BPASS) [8] &
$\sim60\%$ of BPASS matches: $M_2\lesssim5\,M_\odot$ [8] &
7,8 \\
 & & & & &
$18$-$23$ (MESA) [7], $Z\simeq0.007$ &
MESA: $q\gtrsim3$ [7] &
 \\
AT2015fx &
$\sim7250$ &
$\sim1\times10^5$ &
\nodata &
13.6 &
$18$-$20$ (single, solar $Z$) &
\nodata &
9,14 \\
SNhunt248 &
$6500\pm300$ &
$(4\pm1)\times10^5$ &
$\sim500$ &
9.2 &
$30\pm2$ &
pre-outburst variability &
10,14 \\
AT2020hat &
$4800\pm500$ &
$3700\pm600$ &
\nodata &
3.2 &
$\lesssim8$ &
\nodata &
11,14 \\
AT2025abao &
$3500\pm200$ &
$16000\pm4100$ &
$350\pm50$ &
20-10 &
$7\pm2$ (AGB) &
precursor $\sim10$ yr &
12,14 \\
NGC4490-OT2011 &
$14000\pm6500$ &
$(1.3\pm1.2)\times10^5$ &
\nodata &
16.7 &
$30\pm10$ &
strongly extinction dependent &
13,14 \\
V838 Mon\tablenotemark{c} &
$17000\pm1000$ &
$900\pm200$ &
$3.5\pm0.6$ &
74-2 &
$7.5\pm2.5$ &
$M_2=0.1$-$0.5$ (merger model) [17] &
14-18 \\
 & & & & &
 &
post-MS donor (DDI model) [18] &
 \\
\enddata
\tablenotetext{a}{Values adopted from \citet{KaminskiBlagorodnova2026},
based on $M_V=-1.50\pm0.23$ and $V-I=1.05\pm0.15$ from
\citet{Williams2015}. The values depend on the adopted reddening.}
\tablenotetext{b}{Blackbody fit. \citet{Cai2022}, using synthetic
photometry from single star evolution models for the same archival source,
instead obtain $T_{\rm eff}\simeq5900$ K and $L\simeq10^5\,L_\odot$.}
\tablenotetext{c}{The properties listed for V838 Mon correspond to the
B3 V primary in a B3 V plus B3 V decomposition of the unresolved
pre-outburst photometry adopted by \citet{KaminskiBlagorodnova2026}.
The radius is calculated from the adopted $T_{\rm eff}$ and $L$.
The nature of the erupting component is uncertain. Depending on the
adopted reddening, \citet{Tylenda2005progenitor} obtained either an
$8$-$10\,M_\odot$ B1.5 V main sequence primary or a
$\sim5\,M_\odot$ A0.5 pre-main sequence primary.
\citet{Temmink2025b} instead propose that the pre-outburst light was
dominated by the known tertiary, while the erupting donor was
a more massive post-main sequence star undergoing delayed dynamical
instability.}
\tablecomments{Columns 2 to 4 give adopted stellar properties derived
from archival photometry and associated modelling. Column 5 gives the
epoch or range of epochs of the archival photometry, in years before the
outburst. This is the epoch at which the progenitor system was observed,
not the onset of mass transfer, and a donor can remain at its quiescent
brightness long after Roche lobe overflow has begun. Column 6 gives masses
inferred from single star or binary evolution tracks, with the adopted
metallicity where available. Column 7 gives constraints on the binary and
on the mass lost. Each line of columns 6 and 7 is a separate entry, and the
lines of the two columns are not paired. Where an event has several
references, the number in square brackets gives the source of the entry.
The last column lists all references for the event.}
\tablerefs{(1) \citet{Williams2015}; (2) \citet{Macleod2017};
(3) \citet{Blagorodnova2020}; (4) \citet{Blagorodnova2017};
(5) \citet{Blagorodnova2021}; (6) \citet{Pastorello2023};
(7) \citet{Wavasseur2026}; (8) \citet{Cai2022};
(9) \citet{Tartaglia2016}; (10) \citet{Mauerhan2015};
(11) \citet{Pastorello2021b}; (12) \citet{Karambelkar2025};
(13) \citet{Smith2016}; (14) \citet{KaminskiBlagorodnova2026};
(15) \citet{Tylenda2005progenitor};
(16) \citet{KimeswengerEyres2006};
(17) \citet{TylendaSoker2006};
(18) \citet{Temmink2025b}.}
\end{deluxetable*}

\begin{figure}[htbp]
    \centering
    \includegraphics[width=0.47\textwidth]{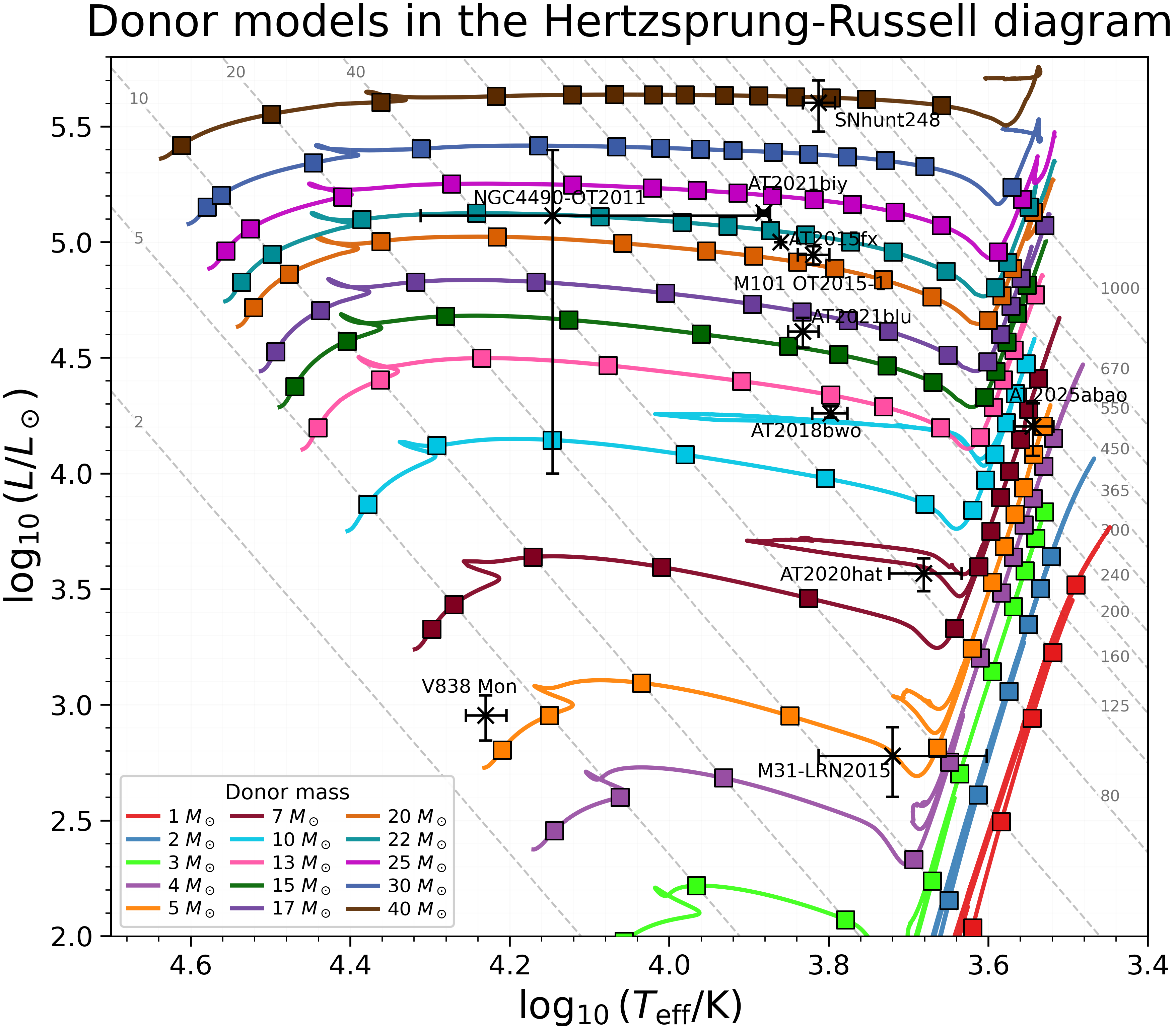}
    \caption{The donor grid and the observed LRN progenitors in the Hertzsprung-Russell diagram. Coloured curves show the post-ZAMS single star tracks. Grey dashed lines are lines of constant radius, labelled in $R_\odot$ along the right edge. Squares mark the donor models of the grid, coloured by donor mass. Black crosses show the observed LRN progenitors with archival pre outburst detections listed in Table~\ref{tab:lrn_progenitors}, with observational uncertainties where available.}
    \label{fig:param_grid}
\end{figure}

\section{Methods}
\label{sec:methods}


The observed LRN progenitors with archival detections and published
temperature and luminosity estimates are listed in
Table~\ref{tab:lrn_progenitors}. These values refer to the epochs of
the archival observations, which may have occurred after the onset of
mass transfer. The donor grid is designed to cover the region of the
HR diagram occupied by these progenitors.


The donor grid covers initial masses from $1$ to $40\,M_\odot$, with
denser sampling between $10$ and $25\,M_\odot$, where several observed
progenitors are located. For each mass, donor models are selected at
the first crossing of radii from a common sequence,
$R/R_\odot=5,10,20,40,80,125,160,200,240,300,365,450,550,670$, $1000$.
The selection is restricted to radii reached by the corresponding
single star track.
For donors of $2\,M_\odot$ and above, an additional compact model is
selected near $1.1R_{\rm ZAMS}$. If it lies within 10 per cent of the
first common radius, only one of the two is kept. Isolated outer grid
points are omitted.

The grid contains 191 donor models. For each of them, we compare the evolution of the first mass transfer episode under conservative and non-conservative mass transfer at three initial mass ratios, $q=M_{\rm donor}/M_2=4,6,10$. The single star tracks, selected grid points, and observed progenitors are shown in Fig.~\ref{fig:param_grid}.


All models are computed with \textsc{MESA} r26.04.1
\citep{Paxton2011,Paxton2013,Paxton2015,Paxton2018,Paxton2019,Jermyn2023},
using its standard equation of state
\citep{Rogers2002,Saumon1995,Irwin2004,Timmes2000,Potekhin2010,Jermyn2021},
opacities
\citep{Iglesias1993,Iglesias1996,Ferguson2005,Poutanen2017,Cassisi2007,Blouin2020},
nuclear reaction rates
\citep{Cyburt2010,Angulo1999,Fuller1985,Oda1994,Langanke2000},
electron screening \citep{Chugunov2007}, and thermal neutrino
losses \citep{Itoh1996}.

The donors have $Z=0.02$, with an Eddington grey atmosphere of fixed
opacity as the surface boundary condition. Convection follows the Ledoux criterion with
$\alpha_{\rm MLT}=2.0$, and semiconvection has an efficiency
$\alpha_{\rm sc}=0.1$.
Step overshooting is included above the hydrogen and helium burning
cores, with $f=0.13$ and $0.15$, respectively, and $f_0=0.02$.
Stellar winds follow the Dutch prescription with a scaling factor
of 0.8, using the de Jager rate at low temperatures.
The reaction network is \texttt{pp\_and\_cno\_extras.net} with
automatic extension.

Mass transfer is followed with a modified \textsc{MESA}
\texttt{binary} module using the RUMT prescription \citep{Ivanova2024},
with its Eddington atmosphere and adiabatic stream options.
The donor is evolved in the binary potential averaged over each equipotential.
The equipotential shapes and their cross sectional areas in the
$L_1$ plane, up to the equipotential through $L_3$, together with
the potentials of the Lagrangian points, are taken from the tables
of \citet{PourmandIvanova2023}.
The equipotential geometry is determined by the instantaneous
  mass ratio and scales with the orbital separation $a$.
The total mass flow rate through the $L_1$ plane,
$\dot M_{\rm stream}$, is obtained by integrating the product of
the local gas density and sound speed over the stream cross section,
from the equipotential through $L_1$ to that of the donor surface.
  We split this integral at the intersection of the equipotential
through $L_2$ with the $L_1$ plane,
so that $\dot M_{\rm stream}=\dot M_{\rm tr}+\dot M_{\rm dir}$,
where $\dot M_{\rm tr}$ is the flow on equipotentials below the
$L_2$ potential and $\dot M_{\rm dir}$ the flow above it.
Equipotentials above the $L_2$ potential are open at $L_2$,
which lies behind the accretor.
We therefore assume that only $\dot M_{\rm tr}$ enters the
accretor's Roche lobe, while $\dot M_{\rm dir}$ leaves the binary
through $L_2$. We refer to the latter as the direct outflow.
It is zero until the donor surface reaches the equipotential
through $L_2$.

For each grid point $(M_{\rm donor},R)$ and mass ratio $q$, we form
a binary with a ZAMS donor of mass $M_{\rm donor}$ and a point mass
companion of mass $M_2$, whose response to accretion is not followed.
The initial orbital separation is chosen so that the donor fills its
Roche lobe when its radius first reaches $R$. It is calculated using
the Eggleton fit for the Roche lobe radius \citep{Eggleton1983},
with the donor mass at $R$ taken from its single star track.
The separation is corrected for orbital widening due to wind mass
loss before RLOF, assuming that the wind carries the donor's specific
orbital angular momentum and is not accreted by the companion.
A grid point is retained only if the donor remains detached until
it reaches $R$ at all mass ratios. 
The Eggleton fit is used only to set the initial separation.
The onset of RLOF and the Roche geometry during mass transfer are
determined from the equipotential tables, so the donor radius at
the actual onset of RLOF can differ slightly from $R$.

We calculate both conservative and non-conservative mass transfer.
In both sets, mass is lost through $L_2$ in two ways.
In addition to the direct outflow $\dot M_{\rm dir}$,
a fraction $f_{L_2}$ of the material transferred into the accretor's
Roche lobe at a rate $\dot M_{\rm tr}$ subsequently escapes through $L_2$.
The fraction $f_{L_2}$ is calculated with the disc model of
\citet{Lu2023}, using our port of their public code.
The model determines the minimum mass loss fraction
from the outer disc for which the Bernoulli parameter of the
remaining disc material does not exceed the potential at $L_2$.
This fraction depends on the mass ratio, the accretor mass, the orbital
separation, and $\dot M_{\rm tr}$, all taken at the current timestep.
The total mass loss rate through $L_2$ is then
$\dot M_{L_2}=\dot M_{\rm dir}+f_{L_2}\dot M_{\rm tr}$.
\citet{Lu2023} find that once the transfer rate $\dot M_{\rm tr}$
exceeds a few times $10^{-4}\,M_\odot\,{\rm yr}^{-1}$,
a fraction of order unity of the transferred mass escapes
through $L_2$.
In our calculations, this loss sets in before the donor surface
reaches the equipotential through $L_2$, while $\dot M_{\rm dir}=0$.
Both outflows carry the
specific orbital angular momentum of $L_2$.
The two sets differ only in the fate of the remainder,
$(1-f_{L_2})\dot M_{\rm tr}$.
In the conservative calculations, it is accreted.
In the non-conservative calculations, the companion mass is fixed,
and this mass is lost from the accretor's Roche lobe
with the accretor's specific orbital angular momentum.
At the same mass ratio $q>1$, fully conservative transfer shrinks
the donor's Roche lobe more per unit donor mass lost than a Jeans
mode wind from the donor or isotropic re-emission from the
companion \citep{Soberman1997}, but less than outflow through
$L_2$ \citep[see Figs.~4 and 5 of][]{Lu2023}.
However, the mass ratio decreases more per unit donor mass lost
when the companion accretes, which can make the conservative set
more stable later in the episode.
A comparison at the onset of RLOF alone does not capture this
evolution.

To assess how much the circumbinary material can add to the
observed progenitor luminosity, we estimate the luminosity of
internal shocks in the $L_2$ outflow with equation (62) of
\citet{Lu2023}.
Assuming that the entire flow through the $L_1$ plane
leaves through $L_2$, we obtain
\begin{equation}
L_{\rm sh,max}=
0.03\,\frac{G(M_{\rm donor}+M_2)\,\dot M_{\rm stream}}{a}.
\end{equation}
The coefficient corresponds to 6 per cent of
$\dot M_{\rm stream}v_{\rm orb}^2/2$, where
$v_{\rm orb}^2=G(M_{\rm donor}+M_2)/a$.
For $0.064\lesssim q^{-1}\lesssim0.78$, which includes
the initial mass ratios of our grid,
a cold $L_2$ outflow is equatorial and radiates at most
0.7 per cent of this power
\citep{Pejcha2016a,Pejcha2016b}.
Our estimate is therefore an upper limit for such outflows,
provided that the sound speed at $L_2$
stays below about $0.15\,v_{\rm orb}$.
We compare it with the donor's photospheric luminosity
at 1 to 20 yr before the end of each calculation.
Both luminosities are bolometric, so their ratio in a
particular photometric band can differ.


We distinguish two instability outcomes: the donor reaches the
outer critical equipotential, or the mass transfer rate runs away
before the donor reaches it. We stop the calculation when the
donor reaches the outer critical equipotential, which passes
through $L_3$ when the donor is more massive than the companion.

The first outcome is outer lobe overflow, which occurs when the
donor surface reaches the outer critical equipotential.
A donor surface between the equipotentials through $L_2$
and $L_3$ lies on an equipotential that is open on the far side
of the accretor, but still bounds the donor on its own far side.
A donor surface beyond the equipotential through $L_3$ lies on
an equipotential that is open on both sides, so that no
equipotential bounds the donor.
The donor can then
no longer maintain hydrostatic equilibrium, regardless of the mass
transfer rate, and
our one dimensional description of the donor ceases to apply.
Mass escapes through $L_2$ before the donor reaches this endpoint,
carrying the specific orbital angular momentum of $L_2$ and
driving orbital shrinkage \citep{Macleod2017,Reichardt2019}.
Once the orbital decay accelerates, simulations show that
coalescence can occur within a few orbits
\citep{Nandez2014,Macleod2018}.
Following
\citet{Paczynski1976}, we take outer lobe overflow to mark the
onset of the common envelope phase.
It was adopted as a stability criterion by
\citet{PavlovskiiIvanova2015} and compared with other criteria
by \citet{Temmink2023}.

The second outcome is a runaway of the mass transfer rate before the donor reaches the outer critical equipotential. We identify it from the rate history. The rate must show a sustained rise, with a terminal e-folding time
\begin{equation}
    \tau_{\rm e}=
    \left(\frac{{\rm d}\ln|\dot M|}{{\rm d}t}\right)^{-1}
    \leq0.1\,\tau_{\rm th},
\end{equation}
where $\tau_{\rm th}$ is the thermal timescale of the donor at that time. We take such a runaway to mark the onset of the common envelope, as the donor can no longer readjust thermally to the mass loss. 
The outcome is not sensitive to this threshold, as the runaways found are faster by orders of magnitude (Sect.~\ref{sec:results}).
We let \textsc{MESA} run until it fails to advance the model. We do not restart a failed run if its final timestep is shorter than $10\,{\rm s}$, since at such timesteps even $10^5$ models would cover too little physical time to follow the subsequent evolution.

Both criteria are applied to the first mass transfer episode,
which begins when the donor photosphere reaches the equipotential
through $L_1$. If neither instability criterion is met, we consider
the episode to have ended in detachment once the photosphere has
remained inside this equipotential for $0.1\tau_{\rm th}$.
Shorter interruptions are part of the episode, and later episodes
are not classified.

We classify the first mass transfer episode as stable if neither
instability criterion is met. For stable episodes, we record one
of three outcomes: sustained detachment, continued transfer at
the donor's thermal rate, or continued transfer at a lower rate
after mass ratio reversal.
Mass ratio reversal is recorded separately, since a donor
can reverse the mass ratio and still reach one of the two instability
endpoints. These labels are shown in the outcome maps but do not
affect where the common envelope onset is placed.

As an additional diagnostic of how fast the orbit evolves,
we calculate in post-processing the ratio of the Euler
to the centrifugal acceleration in the corotating frame,
$\epsilon_{\rm E}=|\dot\Omega|/\Omega^2$, which is
$|\dot P_{\rm orb}|/2\pi$ for a circular orbit.
The Roche potential neglects the Euler term, so it holds
only for $\epsilon_{\rm E}\ll1$.
This ratio does not enter the classification
or the termination of the calculations.
To assess the validity of the Roche potential throughout
the mass transfer episode, we determine how long before the
end of each calculation $\epsilon_{\rm E}$ first reaches
1, 5, and 10 per cent.

We release the inlists for both the single star evolution and
the binary calculations, and the model grid, on Zenodo
\citep{Ivanova2026LRNdata}
The repository also includes the initial ZAMS models.
The model grid is presented as databases for both sets of
calculations, including the initial orbital separations and
the properties of the donors at the onset and end of mass
transfer, at the final calculation point, and at
1, 3, 5, 10, 15, and 20 yr before it.
An accompanying Python script matches observed progenitors
to these databases at their archival epochs.
The modified source routines will be released with a
forthcoming paper on the critical mass ratios.

\begin{deluxetable*}{llrrrrrrl}
\tabletypesize{\scriptsize}
\tablewidth{\textwidth}
\setlength{\tabcolsep}{3pt}
\tablecaption{Typical properties of the donor groups during mass transfer.
\label{tab:donor_groups}}
\tablehead{
\colhead{Donor group ($N$)} & \colhead{Outcome} &
\colhead{$t_{\rm RLOF}$} & \colhead{$t_{L_2}$} &
\colhead{$\Delta M$} & \colhead{$|\dot M|_{\rm max}$} &
\colhead{$L_{\rm end}/L_0$} & \colhead{$T_{\rm eff,end}/T_{\rm eff,0}$} &
\colhead{Timing of $\Delta\log L$} \\
\colhead{} & \colhead{} & \colhead{(yr)} & \colhead{(yr)} &
\colhead{($M_\odot$)} & \colhead{($M_\odot\,\mathrm{yr}^{-1}$)} &
\colhead{} & \colhead{} & \colhead{}}
\startdata
Massive YSGs (118) & OL & 270 & 160 & 0.37 & 0.0065 & 0.83 & 0.99 & 1\% in final yr \\[6pt]
RSGs (70) & OL & 11 & 1.1 & 0.13 & 0.25 & 1.3 & 1.02 & 80\% in final yr \\[6pt]
Giants ($1$--$10\,M_\odot$) (141) & OL & 22 & 0.93 & 0.034 & 0.15 & 1.5 & 1.07 & 91\% in final yr \\[6pt]
HG/post-MS (166) & Runaway & 690 & 270 & 0.5 & 0.03 & 0.079 & 0.74 & \shortstack[l]{95\% after onset (220 yr)} \\[6pt]
MS (78) & Runaway & 43000 & 230 & 0.37 & 0.0015 & 0.007 & 0.33 & \shortstack[l]{97\% after onset (840 yr)} \\
\enddata
\tablecomments{All values are medians over the indicated groups.
OL denotes outer lobe overflow. The first three groups reach the outer lobe.
The first two groups are donors
of 13 to $40\,M_\odot$ reaching the outer lobe, operationally
assigned to the YSG and RSG groups, respectively, using a boundary at
$T_{\rm eff,RLOF}=4250$ K. The last two groups are runaways,
with positive and zero helium core mass at RLOF, respectively,
used as a proxy for post-MS and MS evolution.
All end points refer to the last calculated model.
$t_{\rm RLOF}$ and $t_{L_2}$ are measured from RLOF and the first
crossing of the $L_2$ equipotential to that model.
The latter is given only for donors that cross it (128/166, 14/78 for the two runaway groups, respectively).
$\Delta M$ is the decrease in donor mass since RLOF.
$L_0$ and $T_{\rm eff,0}$ are the values at RLOF.
The percentages give the median fraction of the net change
in $\log L$ during the final year for the outer lobe donors
and after the recorded runaway onset for the runaway donors,
with the median time from that onset to the last model in parentheses.
For these fractions only, we require $|\Delta\log L|>0.05$
and that the corresponding epoch is available after RLOF
(85/118, 70/70, 138/141 and 155/166, 72/78 for the five groups, respectively).}
\end{deluxetable*}

\begin{deluxetable*}{lllllllll}
\tabletypesize{\scriptsize}
\tablewidth{\textwidth}
\setlength{\tabcolsep}{3pt}
\tablecaption{Donors that match the observed progenitors at the
archival epochs, compared with published masses and masses
obtained by matching the end points of the mass transfer episodes.
\label{tab:lrn_archival_matches}}
\tablehead{
\colhead{} &
\colhead{Published} &
\colhead{Matching at} &
\multicolumn{6}{c}{Best matches at archival epochs} \\
\cline{4-9}
\colhead{Event} &
\colhead{$M_1$} &
\colhead{MT endpoint} &
\colhead{Donor $(M_{\rm d},R_{\rm RLOF},q)$} &
\colhead{Epoch} &
\colhead{$T_{\rm eff}$} &
\colhead{$L$} &
\colhead{$L_{\rm sh,max}$} &
\colhead{Uncertainties} \\
\colhead{} &
\colhead{($M_\odot$)} &
\colhead{($M_\odot$)} &
\colhead{($M_\odot$, $R_\odot$)} &
\colhead{(yr)} &
\colhead{(K)} &
\colhead{($L_\odot$)} &
\colhead{($L_\odot$)} &
\colhead{}
}
\startdata
M101 OT2015-1 & $18\pm1$ &
22, 28.6\tablenotemark{i}
 & (22, 240, 10) & 15 & 6460 & $9.34\times10^{4}$ & 200 & reported \\
 & & & & 8 & 6480 & $9.06\times10^{4}$ & 250 & reported \\
AT2015fx & 18-20 &
22-25\tablenotemark{e}, 28.7\tablenotemark{i}
 & (22, 200, 10) & 13.6 & 7040 & $9.7\times10^{4}$ & 186 & expanded \\
AT2021biy & 17-24 &
22-30\tablenotemark{e}
 & (25, 200, 6) & 17.5 & 7650 & $1.3\times10^{5}$ & 284 & expanded \\
SNhunt248 & $30\pm2$ & 40
 & (40, 450, 6) & 9.2 & 6520 & $3.78\times10^{5}$ & 152 & reported \\
AT2018bwo & 11 (s), 12-16 (b) &
5-10\tablenotemark{e}, 10-15\tablenotemark{e}, 25
 & (17, 160, 6) & 14 & 6160 & $1.84\times10^{4}$ & $1.09\times10^{3}$ & reported \\
AT2021blu & $14\pm1$ (s), 13-16 (b) &
13-20\tablenotemark{e}, 20-22\tablenotemark{e}
 & (25, 300, 4) & 15 & 6850 & $4.16\times10^{4}$ & $3.05\times10^{3}$ & reported \\
 & & & (20, 200, 10) & 5 & 6610 & $6.14\times10^{4}$ & 394 & expanded \\
 & & & (22, 300, 6) & 5 & 6080 & $5.08\times10^{4}$ & $1.32\times10^{3}$ & expanded \\
AT2020hat & $\lesssim8$ & 2-3
 & (10, 125, 6) & 3.2 & 4950 & $4.65\times10^{3}$ & 961 & expanded \\
 & & & (13, 125, 10) & 3.2 & 5300 & $5.34\times10^{3}$ & $1.45\times10^{3}$ & expanded \\
AT2025abao & $7\pm2$ & 4-7
 & (7, 365, 10) & 20 & 3500 & $1.73\times10^{4}$ & 0.647 & reported \\
 & & & & 10 & 3490 & $1.74\times10^{4}$ & 1.44 & reported \\
M31LRN 2015 & 3-5.5 (s), 6-10 (b) &
1-4, 2-5, 5.7\tablenotemark{i}, 10\tablenotemark{e}
 & (5, 40, 10) & 10.5 & 4530 & 614 & 6.41 & reported \\
 & & & (7, 40, 10) & 10.5 & 5370 & 588 & 194 & reported \\
\enddata
\tablenotetext{e}{Endpoint matches within expanded uncertainties.}
\tablenotetext{i}{Interpolated endpoint matches from
Table~\ref{tab:lrn_interpolated}.}
\tablecomments{Published masses are from
Table~\ref{tab:lrn_progenitors}, from single star tracks (s)
or binary models (b).
Column 3 gives the initial masses of donors whose end points
match the observed progenitors, separately for donors that
have brightened, faded, or hardly changed.
For each branch, we list the calculated matches within the
reported uncertainties, or within expanded uncertainties
if no such match is found (Table~\ref{tab:lrn_matches}).
Interpolated masses are also listed where they reveal
additional branches or substantially different matching masses
(Table~\ref{tab:lrn_interpolated}).
The donors are from the non-conservative calculations.
A donor is identified by its grid mass, grid radius
$R_{\rm RLOF}$, and initial mass ratio.
The epoch is the time before
the outburst, with the end of the first mass transfer episode
taken to represent the outburst. The luminosity and effective
temperature are evaluated at that epoch by interpolation in time
of $\log T_{\rm eff}$ and $\log L$ in the donor history.
The maximum shock luminosity is evaluated from the binary masses,
orbital period and RLOF transfer rate at the same epoch.
Reported uncertainties are those of
Table~\ref{tab:lrn_progenitors}.
Expanded uncertainties have minimum half widths
$\delta\log T_{\rm eff}=0.05$ and $\delta\log L=0.2$.
The last column refers to the match at the archival epoch.
Matching is assessed before rounding the tabulated values.
The listed donors are examples that match at the archival epochs,
not an exhaustive set or limits on the matching masses.}
\end{deluxetable*}

\section{Results}
\label{sec:results}

\begin{figure*}[htbp]
    \centering
    \includegraphics[width=0.9\textwidth]{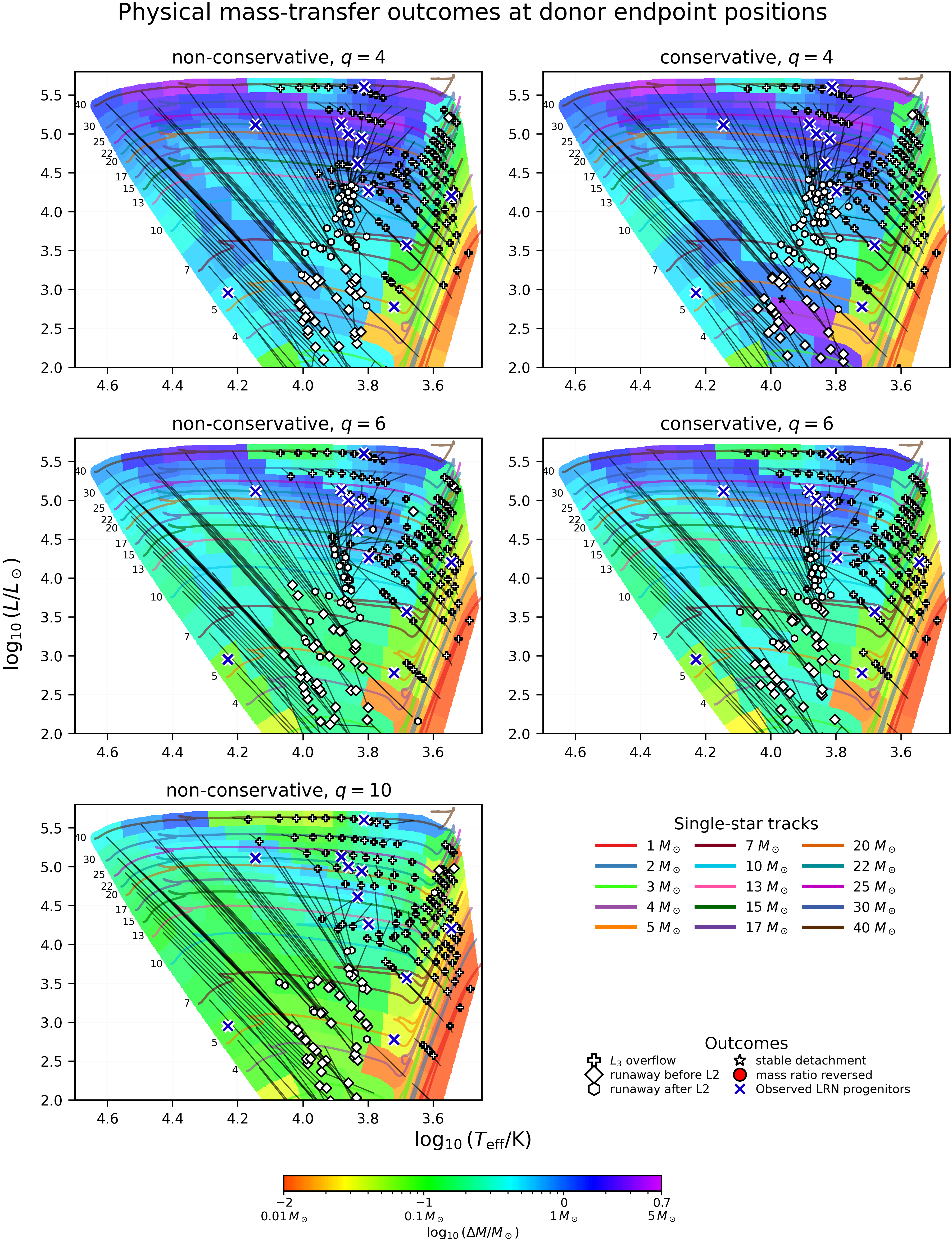}
\caption{
First mass transfer episode outcomes for the donor models of the grid. The left column shows non-conservative mass transfer at $q=4$, 6, and 10, and the right column conservative mass transfer at $q=4$ and 6. Coloured curves show the single star tracks. A fine mesh of the HR diagram is coloured by the mass transferred during the first episode, $\Delta M$, with each mesh cell assigned the value of the nearest initial donor grid point. Endpoint symbols indicate outer lobe overflow (plus), runaway mass transfer that develops before (diamond) or after (hexagon) the donor surface reaches the equipotential through $L_2$, and stable detachment (star). Symbols filled in red mark donors whose mass ratio has reversed by the end of the episode. Segments connect the donor positions at the onset of RLOF and at the end of the episode. Blue crosses mark the observed LRN progenitors listed in Table~\ref{tab:lrn_progenitors}.
}
\label{fig:mt_outcome_hrd}
\end{figure*}

\begin{figure*}[htbp]
    \centering
    \includegraphics[width=0.9\textwidth]{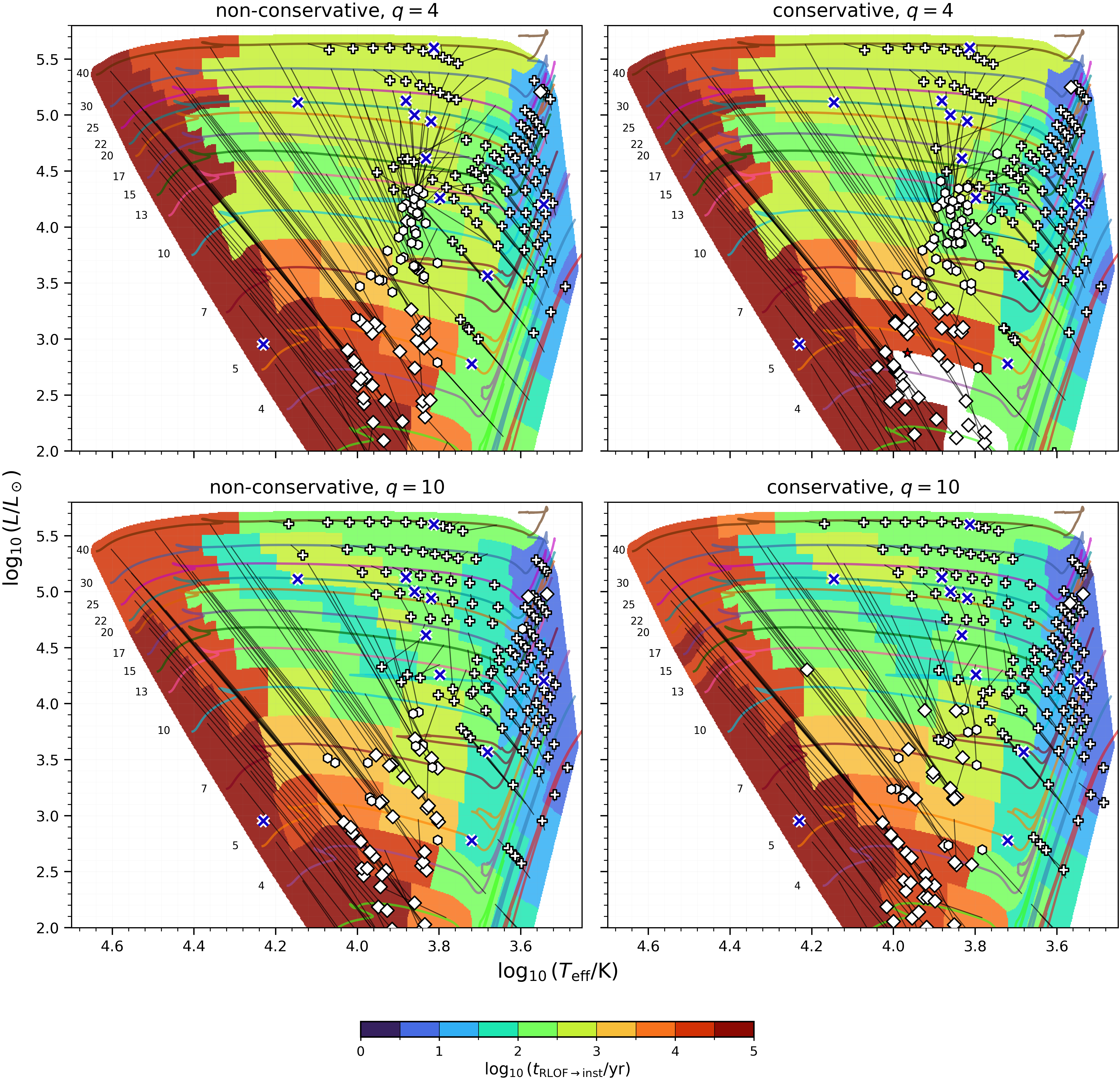}
\caption{
Time from the onset of RLOF to the instability, for $q=4$ (top) and $q=10$ (bottom), with non-conservative (left) and conservative (right) mass transfer. Each mesh cell of the HR diagram is coloured by the time for the nearest initial donor grid point. The instability is outer lobe overflow or the onset of the runaway, whichever occurs first. Cells of donors that remain stable through the first mass transfer episode are left white. Tracks, symbols, segments, and crosses are as in Fig.~\ref{fig:mt_outcome_hrd}.
}
\label{fig:mt_time_hrd}
\end{figure*}

The conservative and non-conservative sets give nearly the same results, because in both the mass transferred at high rates is lost through $L_2$. We describe the non-conservative set and note where the conservative one differs.

\subsection{Outcomes across the HR diagram}

An archival detection provides the luminosity and effective temperature of an LRN progenitor, but not its mass. The usual approach is to infer the mass from single star evolutionary tracks. Our calculations show that this can give approximately the correct answer, but can also overestimate or underestimate the progenitor mass by a factor of two to three.  The difference depends on how mass transfer develops before the common envelope and how far the donor moves in the HR diagram. We consider the donor models of the grid, which cover the luminosity range of observed LRN progenitors.

Figure~\ref{fig:mt_outcome_hrd} shows the outcomes of the first mass transfer episode. In the non-conservative set, every calculation reaches either outer lobe overflow or runaway mass transfer. The two outcomes divide the HR diagram. Donors that fill their Roche lobes while compact run away first, and extended donors reach the outer lobe first. The dividing radius grows with the donor mass, from about $15\,R_\odot$ at $1\,M_\odot$ to a few hundred $R_\odot$ at 20 to $25\,M_\odot$, and falls back to about $100\,R_\odot$ at $40\,M_\odot$. It moves inwards as the mass ratio increases, most strongly for donors of 17 to $30\,M_\odot$. In terms of the surface conditions, the outer lobe is reached first where $\log T_{\rm eff}+0.5\log g\lesssim4.6$ in cgs units, which holds for nine out of ten donors. This is the dependence expected if the outcome is set by the outer convective zone. The radiative gradient scales with $L/M\propto T_{\rm eff}^4/g$, so at a higher $L/M$ the envelope becomes convective at a higher temperature. Low mass donors reach the outer lobe first only once they are on the giant branch, at about 4300 K, and the most massive ones already in the Hertzsprung gap, at $10^4$ K.

The outcome is also insensitive to accretion by the companion. 
At $q=6$, the conservative and non-conservative calculations give the same outcome for 184 of 190 common donors, and the two panels of Fig.~\ref{fig:mt_outcome_hrd} are nearly indistinguishable. The same holds at $q=10$, with the same outcome for 186 of 191 donors, so for this mass ratio we show only the non-conservative panel.
Only two donors avoid the instability altogether. Both are conservative, of 3 and $4\,M_\odot$ at $10\,R_\odot$ and $q=4$ (Fig.~\ref{fig:mt_outcome_hrd}). They transfer much of their mass at low rates, where the companion accretes it, and the mass ratio reverses before the transfer runs away.

The times from RLOF to the instability are compared in
Fig.~\ref{fig:mt_time_hrd}. They typically agree within 20
per cent between the two sets, as do the transferred masses.
Table~\ref{tab:donor_groups} summarises the typical
properties of the donor groups for the non-conservative
calculations. The conservative calculations give similar
values. Even by the end of the calculation, the donors
typically lose at most a few per cent of their mass,
so the fate of this mass has little effect on the orbit.
For donors that reach the outer lobe, most of
it is lost through $L_2$ in both sets.
The stability boundary thus lies below $q=4$ for all donors
of the grid without accretion, and for all but these two
with it. We leave the critical mass ratios to a separate paper.

For the runaway cases, the times in
Fig.~\ref{fig:mt_time_hrd} are counted to the onset
of the runaway, and the calculations continue beyond it.
The times in Table~\ref{tab:donor_groups} are counted
to the end of the calculation.
For main sequence donors this last phase adds a few per
cent to the time. For Hertzsprung gap donors it typically
adds a quarter, and for a third more than doubles it.
At the end of the calculation, the terminal e-folding time
is typically less than a per cent of the time since RLOF.
The transferred masses are those at the end of the calculation
and are lower limits, as a significant fraction is lost during
the last e-folding time alone.
The runaways are not marginal. Their terminal e-folding time
is typically several hundred times shorter than the donor's
thermal timescale at RLOF, well below the adopted threshold.

In both sets, about 60 per cent of the donors that
reach outer lobe overflow reach an $\epsilon_{\rm E}$ of
5 per cent, and fewer than 30 per cent attain 10 per cent.
The former threshold is reached typically only 50 days
before the end of the calculation, with less than
1.2 yr remaining in all such models.
The remaining time is typically one per cent of the
duration of mass transfer, and at most 15 per cent.
The 10 per cent threshold is reached typically only
33 days before the end of the calculation, and in all
such models less than 0.62 yr before it.
For donors that develop a runaway, $\epsilon_{\rm E}$
almost always remains below 5 per cent.
Thus, even if the applicability of the Roche potential
were restricted to $\epsilon_{\rm E}$ below 5 per cent,
the inferred duration of mass transfer before the common
envelope would change little.

The two figures and Table~\ref{tab:donor_groups}
show why a progenitor's position in the
HR diagram does not uniquely determine its mass.
Extended massive donors reach the outer lobe with little
displacement, so the mass inferred from single star tracks
is close to the actual mass. Less massive giants brighten
mainly in about the last year before the outer lobe, and
then appear up to three times as massive as they are.
Donors that run away first become much fainter and
end at the position of stars two to three times
less massive.
We examine these groups in turn, including how long
the donor remains in its altered state before the
end of the calculation.
Table~\ref{tab:lrn_archival_matches} compares the published
progenitor masses with those obtained by matching the end points
of the episodes and gives examples of donors that match at
the archival epochs. Details of the endpoint matching,
including interpolated donors, are given in
Appendix~\ref{app:endpoint_matching}.

\subsection{Evolved massive donors}

Donors of 13 to $40\,M_\odot$ that fill their Roche lobes
beyond the dividing radius reach the outer lobe almost always
before a runaway can develop. How fast they reach it depends
on their effective temperature at RLOF. Donors hotter than
about 4250 K, which include the yellow supergiants, take a
few hundred years. Red supergiants, which are cooler,
take only about 10 yr, with peak mass transfer rates
almost forty times higher (Table~\ref{tab:donor_groups}).
The $40\,M_\odot$ donors do not become this cool within
the grid and take several hundred years at all radii.

For the red supergiants, the Euler acceleration is no longer negligible by the time the outer lobe is reached. 
It exceeds 10 per cent of the centrifugal acceleration in two out of three of these calculations, and reaches up to a third of it for the most extended donors.
This happens only at the very end of the episode, after the donor has crossed the equipotential through $L_2$ and well after the orbital period has started to change by more than 5 per cent per orbit. If the Roche description is taken to fail at that point, the common envelope starts only slightly earlier than shown in Fig.~\ref{fig:mt_time_hrd}. For the hotter donors, the Euler acceleration stays below 2 per cent.

Despite the high mass transfer rates, the donor hardly
changes its appearance. It typically loses about one
per cent of its mass, and its luminosity and temperature
change little (Table~\ref{tab:donor_groups}).
The hottest yellow supergiants become slightly cooler,
and those cooler than about 6000 K slightly hotter.
Red supergiants keep their temperature and brighten a little.
At the end of the episode, the donor still lies on the
single star track of its own mass.
Only donors of 13 to $25\,M_\odot$ close to the dividing line
change more.
They can brighten or fade by a factor of three,
or become hotter by a half.

Four of the observed progenitors lie in this region:
M101 OT2015-1, AT2015fx, AT2021biy, and SNhunt248.
The first three are matched only by donors of 20 to $30\,M_\odot$,
and SNhunt248 only by donors of $40\,M_\odot$.
The grid has a single metallicity, $Z=0.02$, while the progenitors have different ones (Table~\ref{tab:lrn_progenitors}). We expect this to shift the matching masses, but not the route by which a donor reaches the position of a progenitor.
In all four cases, the matching donors have hardly moved in the HR diagram, so accounting for the archival epochs leaves these
mass estimates almost unchanged
(Table~\ref{tab:lrn_archival_matches}).
No calculated donor that has substantially faded during
mass transfer reaches them.
At $q=4$ interpolation between runs of different outcomes gives
matches that have faded by about a factor of two, but these need
not correspond to real evolutionary tracks.
This differs from the picture in which yellow supergiant progenitors are donors that have faded by up to an order of magnitude on the way to a delayed dynamical instability \citep{KaminskiBlagorodnova2026}. In the binary models behind that picture, the mass transfer rate at which the donor reaches the $L_2$ and $L_3$ potentials was left undetermined \citep{Blagorodnova2021}. In our calculations, these donors reach the outer lobe first.

Thus, even if an archival image is taken after the onset of RLOF, such a progenitor looks essentially as it did before mass transfer. Its mass can be inferred from single star tracks without a substantial correction for the preceding binary interaction.

\begin{figure}
\centering
\includegraphics[width=\columnwidth]{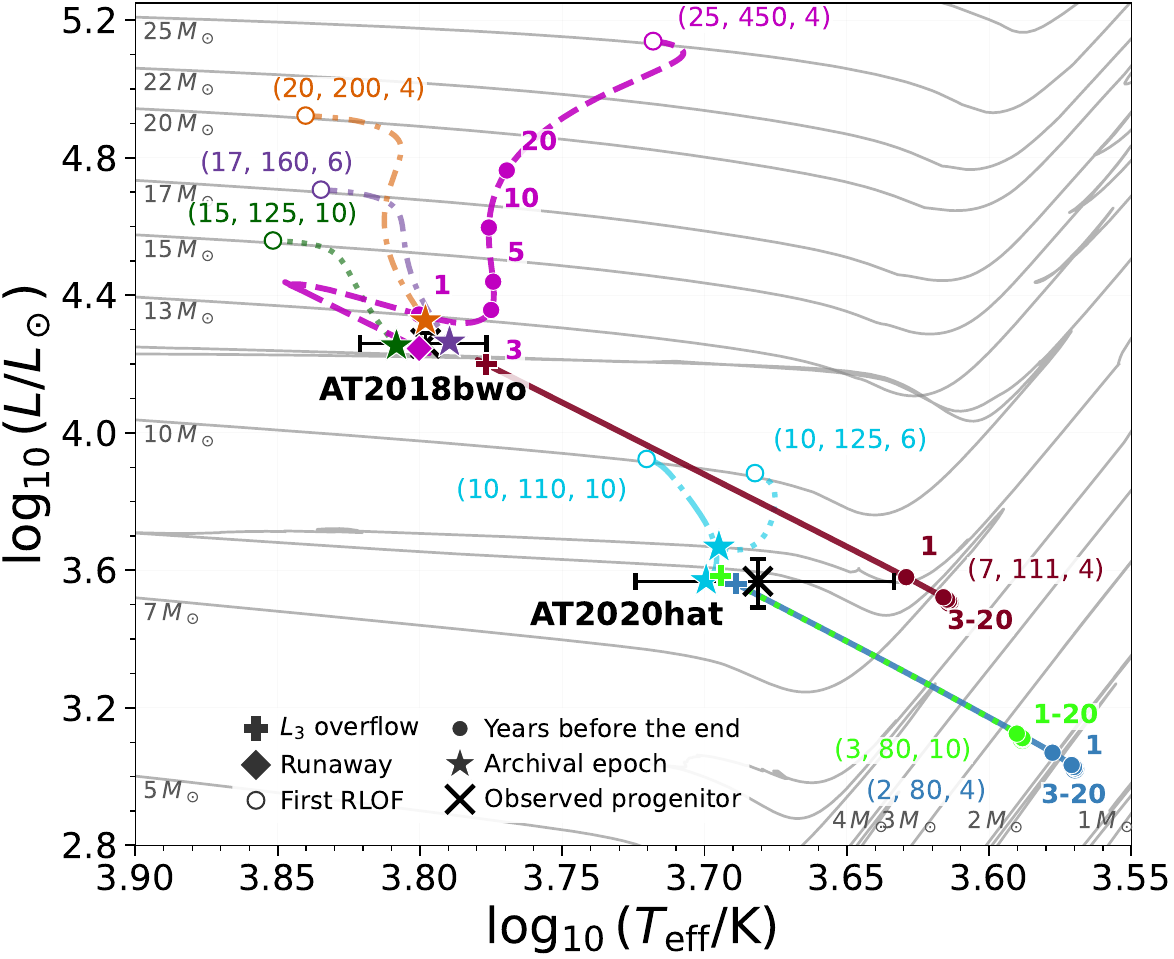}
\caption{Evolutionary tracks of selected donors for AT2018bwo
and AT2020hat during non-conservative mass transfer, labelled by
$(M_{\rm d},R_{\rm RLOF},q)$, with masses and radii in solar units.
Grey lines show single star tracks.
The archival epochs are 14 yr before the outburst for
AT2018bwo and 3.2 yr for AT2020hat.
The $(7,111,4)$ and $(10,110,10)$ models are outside
the original grid.
Tracks and epoch markers use a 1 yr moving average.
Line styles only distinguish overlapping tracks.}
\label{fig:matched_tracks}
\end{figure}

\subsection{Giants of 1 to 10 solar masses}

Giants of 1 to $10\,M_\odot$ beyond the dividing radius also
reach the outer lobe first, and faster than the massive yellow
supergiants. They typically take 20 yr, with
about a year remaining after the donor crosses the equipotential
through $L_2$. They lose only about one per cent of their mass,
despite the high peak transfer rates
(Table~\ref{tab:donor_groups}).
By the time they reach $L_3$, the Euler acceleration is close
to 10 per cent of the centrifugal acceleration.

Unlike the massive donors, these giants change their appearance.
They become brighter and hotter (Table~\ref{tab:donor_groups}),
with a fifth of them brightening by more than a factor of three.
The change is largest at $q=4$ and for donors of 4 to
$10\,M_\odot$ at 80 to $125\,R_\odot$, which typically become
four times brighter and a third hotter.
At $q=10$ the typical brightening is only 30 per cent.
A donor that has brightened leaves the giant branch and lies
on the track of a more massive star, of up to three times
its mass.

Three of the observed progenitors lie in this region. We first
compare their positions with the end points of the episode
(Tables~\ref{tab:lrn_archival_matches}
and \ref{tab:lrn_matches}).
Within the expanded uncertainties, AT2025abao is matched
only by donors of 4 to $10\,M_\odot$ that have hardly moved,
and AT2020hat only by donors of 2 to $4\,M_\odot$
that have brightened. M31LRN 2015 is matched both by donors
of 2 to $5\,M_\odot$ that have hardly moved and by donors
of 1 to $4\,M_\odot$ that have brightened.
For M31LRN 2015, single star tracks gave 3 to $5.5\,M_\odot$
\citep{Macleod2017}, and binary models followed to a delayed
dynamical instability gave 6 to $10\,M_\odot$
\citep{Temmink2025b}. In our calculations one such donor,
of $10\,M_\odot$, also matches within the expanded
uncertainties.

The archival images, however, do not show these end points.
They were taken 3.2 yr before the outburst for AT2020hat
and 10.5 yr before for M31LRN 2015
(Table~\ref{tab:lrn_progenitors}).
The donors transfer mass for tens to more than a hundred years,
but about 90 per cent of the change in $\log L$ occurs
in the last year (Table~\ref{tab:donor_groups}).
Before that they typically change by a few hundredths of a
magnitude per decade.
Even an image taken a few years before the outburst therefore
shows a donor that already transfers mass but is almost unchanged.

Figure~\ref{fig:matched_tracks} illustrates this for AT2020hat.
The donors of 2 and $3\,M_\odot$ reproduce its observed position
at outer lobe overflow, but are still much cooler and fainter
3.2 yr earlier.
At the archival epoch, donors of 10 and $13\,M_\odot$ match
within the expanded uncertainties
(Table~\ref{tab:lrn_archival_matches}).
An additional calculation of a $10\,M_\odot$ donor reproduces
the observed position within the reported uncertainties.
Thus, accounting for the archival epoch excludes the brightened
donors and favours more massive donors that have faded by that epoch.
For M31LRN 2015, the archival epoch likewise excludes the
brightened donors, but admits both donors close to the single
star mass estimates and more massive donors that have faded.
The earliest images of AT2025abao, taken 20 yr before the
outburst, predate RLOF for most of its donors, and its matching
masses hardly change.

For an observer, the mass inferred from single star tracks
can be close to the actual mass of a giant that has hardly
changed, as for AT2025abao. For giants that brighten, it can
be an overestimate if the image was taken within about a year
of the outburst, with the actual donor mass as low as a third
of the inferred mass. At earlier archival epochs, a more massive
donor that has faded can also reproduce the observed position.

\subsection{Main sequence and Hertzsprung gap donors}

Donors inside the dividing radius run away before they reach the outer lobe. They form two groups, main sequence and Hertzsprung gap donors, whose typical times to runaway differ by about
two orders of magnitude (Fig.~\ref{fig:mt_time_hrd}).

Main sequence donors run away only after a prolonged phase
of mass transfer, typically $4\times10^4$ yr.
The time ranges from $3\times10^4$ yr for the most massive
donors to $(1-2)\times10^5$ yr for donors of 2 to $5\,M_\odot$.
They typically lose 0.1 to $1\,M_\odot$,
a few per cent of their mass, even over such a long
episode (Table~\ref{tab:donor_groups}).
The terminal e-folding time of the rate is typically a few
tens of years. The donor is far from thermal equilibrium,
and both its luminosity and its effective temperature fall.
Donors of 13 to $40\,M_\odot$ typically become more than
a hundred times fainter and three times cooler, ending at
100 to $1500\,L_\odot$ and 8000 to $10^4$ K, where single
stars of only 3 to $6\,M_\odot$ are found.
Donors of 4 to $10\,M_\odot$ fade by a factor of about 50
and end below the luminosities of the observed progenitors.

Hertzsprung gap donors run away much sooner, typically
after 400 yr. The time shortens with mass ratio, from about
600 yr at $q=4$ to about 150 yr at $q=10$, and is longer,
of order $10^3$ yr, for donors below $13\,M_\odot$.
The calculations typically end about 700 yr after RLOF
(Table~\ref{tab:donor_groups}).
The terminal e-folding time is a few years.
What these donors look like at the end of the episode
depends on their mass.
Donors of 13 to $40\,M_\odot$ transfer about $0.8\,M_\odot$
and fade, by a factor of 70 at $20\,R_\odot$ and of five
at $300\,R_\odot$.
They end in the region of the yellow supergiants, at the
position of single stars two to three times less massive.
Donors of 4 to $10\,M_\odot$ fade by a factor of about ten.
Donors of 1 to $3\,M_\odot$ change in either direction,
and more than half of them brighten, as the more extended giants
of the same mass do.
Most of the massive donors at $80\,R_\odot$ and beyond cross
the equipotential through $L_2$ before the runaway develops.

No calculation ends at the position of V838 Mon.
This is consistent with the suggestion that its pre outburst photometry
is dominated by the tertiary and does not constrain the donor
\citep{Temmink2025b}.
No main sequence donor ends at the position of an
  observed progenitor.

The displacement is not spread over the mass transfer.
A donor stays close to its original position while the rate
is low.
For both groups, more than 90 per cent of the net change
in $\log L$ typically occurs after the onset of the runaway
(Table~\ref{tab:donor_groups}).
At the onset of the runaway, which comes after 98 per cent
of the episode for main sequence donors, the donor
has typically faded by less than a fifth.
It fades by the remaining two orders of magnitude in the
last $10^3$ yr.
Hertzsprung gap donors fade by an order of magnitude
within a few hundred years.
A faded donor is thus seen for centuries, not for the
whole episode.

For donors that fade during mass transfer, the mass
inferred from single star tracks is a lower limit.
The actual donor mass can be two to three times the inferred
mass if it filled its Roche lobe in the Hertzsprung gap,
and still higher if it did so on the main sequence.

\subsection{Where the routes meet}

Two of the observed progenitors, AT2018bwo and AT2021blu, lie at the
dividing line. Their positions are matched by the end points
of donors that have brightened, faded, or hardly moved in the HR
diagram (Tables~\ref{tab:lrn_archival_matches}
and \ref{tab:lrn_matches}).
Within the expanded uncertainties,
AT2018bwo is reached by donors of 5 to $10\,M_\odot$ that have
brightened, by donors of 10 to $15\,M_\odot$ that have hardly moved,
and by donors of 15 to $25\,M_\odot$ that have faded.
AT2021blu is reached by donors of 13 to $20\,M_\odot$ that have
hardly moved and by donors of 20 and $22\,M_\odot$ that have faded.
All these calculations end within 40 to 700 yr of RLOF.
For AT2018bwo, published binary models gave 12 to $16\,M_\odot$
\citep{Blagorodnova2021}. Our range is wider on both sides.

The archival epoch narrows this range.
Figure~\ref{fig:matched_tracks} shows how donors of 7 and
$25\,M_\odot$ approach the position of AT2018bwo from opposite
directions.
The brightened donors cross $L_2$ less than a year before
the end.
At the epoch of the archival detection, 14 yr before
the outburst, they were still red giants near 4000 K,
several times fainter than the progenitor,
and do not represent it.
The donors of 13 to $22\,M_\odot$ remain, most of them faded.
The donor of $25\,M_\odot$ was then still more than twice
as luminous as the progenitor.
The epoch can also admit a donor that does not match at
the end point.
The donor of $17\,M_\odot$ in
Table~\ref{tab:lrn_archival_matches}
matches at the archival epoch, having faded by about
a factor of three, but is too hot at the end of the episode.
Figure~\ref{fig:matched_tracks} shows examples of such
matches for donors of 15, 17, and $20\,M_\odot$.
For AT2021blu, a donor of $25\,M_\odot$ matches within the
reported uncertainties 15 yr before the outburst, whereas
donors of 20 and $22\,M_\odot$ match within the expanded
uncertainties 5 yr before it (Table~\ref{tab:lrn_archival_matches}).
The archival epoch can thus also reveal matches at higher
masses than those obtained from the end points.

\subsection{Archival epochs and precursors}

The archival images of the extragalactic progenitors were taken
3 to 20 yr before the outbursts (Table~\ref{tab:lrn_progenitors}).
What such an image shows depends on how this interval compares
with the duration of the mass transfer
(Table~\ref{tab:donor_groups}).
For main sequence and Hertzsprung gap donors, and for massive
yellow supergiants, the mass transfer lasts hundreds of years
or more.
The image then shows a donor long into mass transfer.
A yellow supergiant that reaches the outer lobe still looks
as it did before RLOF, while a massive donor that runs away is caught
in its final fading, and how faint it appears depends on the
epoch. For red supergiants and for giants beyond about
$200\,R_\odot$, the mass transfer typically lasts only 10 to
20 yr, which is comparable to the archival baseline.
The earliest images of such a progenitor can predate RLOF.

Whether the donor itself changes measurably before the outburst
also depends on the group. We describe changes in bolometric
magnitude.
A giant of 1 to $10\,M_\odot$ changes slowly through most of the
episode, typically by 0.03 mag per decade. Most of its brightening
and heating occurs within about the last year, with a
brightening of typically 0.4 mag, and of about 1 mag for the
half that brighten most.
A red supergiant does the same, by about 0.2 mag.
Such a late brightening resembles the precursor of M31LRN 2015,
which rose over 2 yr and became hotter \citep{Blagorodnova2020},
although by 3 mag.

The 7 yr of precursor brightening reported for AT2025abao
\citep{Karambelkar2026} are comparable to the 6 to 9 yr of
mass transfer in the two sets for the matching model of
Table~\ref{tab:lrn_archival_matches}.
This is only a few orbital periods.
In this model, however, the donor brightens appreciably only
in the last year, and $L_{\rm sh,max}$ stays below one per cent
of its luminosity until then.
Our calculations do not account for heating by tidal
dissipation or by the interaction of the companion with
the donor's envelope.
\citet{Karambelkar2026} attribute the precursor to energy
deposition by the companion inspiralling within the common
envelope.

\citet{Temmink2025b} found a brightening with rising effective
temperature for Hertzsprung gap donors before a delayed dynamical
instability. We find similar changes in donors of 3 to
$10\,M_\odot$ that develop a runaway. They initially fade by
more than an order of magnitude and then brighten by about 0.6 mag
and become hotter over the last 20 yr. This behaviour is found
in both the conservative and non-conservative calculations.
The more massive Hertzsprung gap donors behave differently.
They typically continue to fade, by about 2 mag over the
last 20 yr.
Main sequence donors fade on average by less than 0.1 mag
per decade over the last $10^3$ yr, but those of 13 to
$40\,M_\odot$ typically by more than 3 mag over the last 20 yr.

A massive yellow supergiant that reaches the outer lobe changes
little and can fade slightly. A precursor brightening, as observed
for M101 OT2015-1 \citep{Blagorodnova2017}, therefore cannot come
from the donor's photosphere in these models.

The estimated contribution of internal shocks in the $L_2$ outflow
to the observed luminosity differs between the two outcomes.
In both sets, for donors that reach $L_3$,
the median ratio of $L_{\rm sh,max}$ to the donor's photospheric
luminosity is below one per cent at 3 to 20 yr before the end
of the calculation.
For donors that develop a runaway, the median ratio is
about 10 per cent at 20 yr and exceeds unity at 3 yr before
the end.
Even if the actual shock luminosity is an order of magnitude
below our estimate, it exceeds the photospheric luminosity
of some of the faded donors.
Among the donors matching at the archival epochs
(Table~\ref{tab:lrn_archival_matches}),
$L_{\rm sh,max}$ is below one per cent of the photospheric
luminosity for the four most luminous progenitors,
but reaches about 30 per cent for some of the less
luminous ones.
Thus, shocks in the outflow generally add little to the light
of donors approaching $L_3$, whose photospheric luminosities
can be recovered from archival observations if the line of sight
is not obscured.
The light from binaries approaching a runaway need not be
dominated by the donor.

\section{Conclusions}
\label{sec:conclusion}

We followed the first episode of Roche lobe overflow for donors spanning the region of the HR diagram occupied by observed LRN progenitors. We compared conservative and non-conservative mass transfer at initial mass ratios $q=4$, 6, and 10, including angular momentum loss through $L_2$ in both cases. The critical mass ratios for systems that enter the common envelope, for use in binary population synthesis, will be presented in a separate paper. Compact donors generally develop a runaway of the mass transfer rate before reaching $L_3$. More extended donors generally reach $L_3$ first. The dividing radius depends mainly on the donor mass. It moves inwards as the mass ratio increases, most strongly for donors of 17 to $30\,M_\odot$. The outcome is largely insensitive to whether the companion accretes, because only a few per cent of the donor mass is transferred before the instability. For donors that reach $L_3$, most of this mass is lost through $L_2$. Even in the conservative set, the companion then typically gains less than one per cent of its own mass.
Its evolution and expansion, which we do not follow,
therefore do not significantly affect the result.

The time available for the progenitor to change its appearance varies by orders of magnitude. Main sequence donors can transfer mass for $10^4$ to a few $10^5$ yr before runaway. Hertzsprung gap donors and massive yellow supergiants typically reach instability within hundreds of years, whereas red supergiants and lower mass giants can reach the outer lobe within decades.
An image taken years before an outburst
therefore shows different things. It can show a yellow
supergiant unchanged since RLOF, a massive donor in
its final fading, or a red supergiant that has not yet filled
its Roche lobe.

The matching donors illustrate how the archival epoch constrains
the interpretation of a progenitor. Different binary
tracks can reproduce the same observed position, and requiring
a match at the observed time before the outburst narrows
these possibilities (Table~\ref{tab:lrn_archival_matches}).
It can also reveal matching donors that would be missed
if only the end points were considered.
Our grid at $Z=0.02$ demonstrates this dependence on
evolutionary history and timing.
The listed donors are examples, not unique or precise models
of the individual observed progenitors.

The inferred donor mass can change in either direction.
Massive donors that reach $L_3$ move little, so single star
tracks give approximately the correct mass.
The four most luminous yellow supergiant progenitors are
matched only by such donors. This differs from the
interpretation of yellow supergiant progenitors as donors
that have faded on the way to a delayed dynamical instability
\citep{Blagorodnova2021,KaminskiBlagorodnova2026}, which rested
on models that did not determine when the donor reaches
$L_2$ and $L_3$.
Most of the brightening of lower mass giants occurs in about
the last year. They can then appear up to three times as massive
as they are.
An image taken earlier shows them almost unchanged.
Donors that fade during mass transfer can instead appear two
to three times less massive, or still less massive if they began
transferring mass on the main sequence.

Near the dividing line, these routes lead to the same position
in the HR diagram.
For AT2018bwo, accounting for the archival epoch excludes
the donors of 5 to $10\,M_\odot$ that have brightened and favours
donors of 13 to $22\,M_\odot$.
For AT2021blu, it reveals a donor of $25\,M_\odot$ that matches
15 yr before the outburst, substantially more massive than the
published $14\,M_\odot$ \citep{Pastorello2023}.
For AT2020hat, donors of 2 to $3\,M_\odot$ match the observed
position at outer lobe overflow, but a donor of $10\,M_\odot$
matches at the archival epoch.
Our grid has a single metallicity. At another metallicity
the dividing radius and the matching masses will shift,
but the donor groups and the directions in which they move
are set by the envelope structure and are expected to remain.
A progenitor position should therefore not be assumed to be
reached by fading alone.

We suggest that the hot, luminous part of the HR diagram
is an avoidance region for LRN progenitors. Donors that
begin mass transfer there fade and cool substantially during
mass transfer, and none below $30\,M_\odot$ remains there
at the end of the calculation.
The region also contains no securely identified donor in
the current archival sample.
The adopted position of V838 Mon lies in a region that none
of our donors reaches at the end of the calculation.
The archival light may therefore not have been dominated
by the donor. It can come from the
tertiary \citep{Temmink2025b}, or from the companion, which
is hotter than a faded donor and can outshine it.

A more puzzling absence is at the much fainter positions where the main sequence donors end. The models populate this region, and the donors move into it during the last $10^3$ yr before the instability, yet we find no identified progenitor there. Such donors may simply be too faint for the archival images of distant events. Material lost during the mass transfer may also obscure the donor, and the companion may outshine it.

The massive Hertzsprung gap donors pose a similar question. They typically fade by more than an order of magnitude and end at 6500 to 9000 K with $10^3$ to $2\times10^4\,L_\odot$. Only the brightest of them reach the positions of AT2018bwo and AT2021blu, and no progenitor is observed in the rest of this region. The donor is unlikely to dominate the light there. Its companion typically receives a few $10^{-2}\,M_\odot\,{\rm yr}^{-1}$, and accretion of one per cent of this outshines the faded donor. The rest leaves through $L_2$ \citep{Lu2023} and can obscure the system.
The archival source may then not be dominated by the donor.

The emission from internal shocks in the $L_2$ outflow
provides another reason why donors approaching a runaway may
be difficult to identify. As the donor fades, the outflow
can become a more luminous source than the donor itself,
even without obscuration along the line of sight.
The light from donors approaching $L_3$ is
generally little affected by shock emission.
Together with obscuration, this may bias the population
of identified LRN progenitors towards donors that reach
outer lobe overflow, making it unrepresentative of the
full population of donors approaching the common envelope.

The observed progenitors point to a central role for outflows
through $L_2$. In the endpoint comparison, every progenitor
with a match is matched by donors that reach $L_3$, and most
are matched by no others.
The remaining matches are donors that run away, almost all
after crossing $L_2$, for AT2018bwo, AT2021blu and M31LRN
2015. Apart from the poorly constrained NGC4490-OT2011,
no donor that runs away before crossing $L_2$ ends within
the reported uncertainties of a progenitor.
Following the evolution beyond $L_2$ is therefore important
for the mass estimate, since the donor can continue to move
in the HR diagram before instability. The outflow itself may
shape the precursor in most of the observed systems.
This is especially important for massive yellow supergiants
that reach $L_3$, which change little and can fade slightly,
as in the model matching M101 OT2015-1.
Their precursor brightening cannot come from the donor's
photosphere.
Lower mass giants and red supergiants, in contrast, brighten
by 0.2 to 1 mag, mainly in about the last year.
Precursors that last longer again point to the outflow.
Interpreting the archival light and precursor evolution
requires accounting for both the donor's evolution and
the material lost through $L_2$, as well as the time
  between the observations and the outburst.
With the publicly available databases and accompanying
Python script, observers can identify possible donors for
newly observed LRN progenitors at their archival epochs
without running binary evolution calculations of their own.

\begin{acknowledgments}
We thank the anonymous referee for a careful reading of
the manuscript and constructive suggestions that helped
improve the paper.
N.I. acknowledges funding from NSERC under Discovery grant No. RGPIN-2025-05603.
D.S.S. acknowledges financial support from NSERC through an Undergraduate Student Research Award (USRA).
N.I. thanks Stephen Justham and Mansi Kasliwal for fruitful discussions during a visit as a guest of the Excellence Cluster ORIGINS (EXC-2094, Project ID 390783311).
This research was enabled in part by support provided by the University of Alberta Digital Research Services (ualberta.ca) and the Digital Research Alliance of Canada (alliancecan.ca).
The MESA grids were computed on the Trillium supercomputer cluster hosted by SciNet.
N.I. and D.S.S. also thank Dmitry Pogosian for allowing them to use the Zeldovich computer cluster for part of the calculations.
N.I. acknowledges the use of OpenAI's ChatGPT and Anthropic's Claude as aids for language editing
and for double checking the consistency of the text with the data.
The plotting and data processing scripts were written by the authors and then verified and improved with the help of Claude and ChatGPT.
The Voronoi mesh used in the figures was produced with a Python script written by ChatGPT.
AI assistance was used only in a supporting role, and the authors remain fully responsible for the content of the paper.
\end{acknowledgments}

\appendix

\section{Detailed endpoint matching}
\label{app:endpoint_matching}

Tables~\ref{tab:lrn_matches} and \ref{tab:lrn_interpolated}
give the calculated and interpolated donors whose end points
match the observed progenitors.

\begin{deluxetable*}{lllllll}
\tabletypesize{\scriptsize}
\tablewidth{\textwidth}
\tablecaption{Calculated donors that match the observed progenitors, compared with published masses.
\label{tab:lrn_matches}}
\tablehead{
\colhead{Event} &
\colhead{Published $M_1$} &
\colhead{Donor $(M_{\rm d},R_{\rm RLOF},T_{\rm eff,RLOF},q)$} &
\colhead{$\Delta\log L$} &
\colhead{Outcome} &
\colhead{$t_{\rm RLOF}$} &
\colhead{$t_{L_2}$} \\
\colhead{} &
\colhead{($M_\odot$)} &
\colhead{($M_\odot$, $R_\odot$, K)} &
\colhead{} &
\colhead{} &
\colhead{(yr)} &
\colhead{(yr)}
}
\startdata
\multicolumn{7}{c}{Runs within the reported uncertainties} \\
\hline
M101 OT2015-1 & $18\pm1$ & (22, 240, 6800, 10) & $-0.1$ & OL & 220 & 150 \\
SNhunt248 & $30\pm2$ & (40, 450, 6900, 4) & $-0.1$ & OL & 700 & 550 \\
 &  & (40, 450, 6900, 6) & $-0.1$ & OL & 470 & 390 \\
 &  & (40, 550, 6200, 6) & $-0.1$ & OL & 500 & 360 \\
 &  & (40, 450, 6900, 10) & 0 & OL & 270 & 240 \\
AT2018bwo & 11 (s), 12-16 (b) & (25, 450, 5200, 4) & $-0.9$ & R$_{\rm a}$ & 330 & 140 \\
AT2020hat & $\lesssim8$ & (2, 80, 3700, 4) & $+0.5$ & OL & 48 & 0.82 \\
 &  & (3, 80, 3900, 10) & $+0.5$ & OL & 22 & 1.2 \\
AT2025abao & $7\pm2$ & (4, 300, 3400, 4) & $+0.1$ & OL & 11 & 0.8 \\
 &  & (4, 365, 3300, 4) & $+0.1$ & OL & 8.4 & 0.77 \\
 &  & (4, 300, 3400, 6) & $+0.1$ & OL & 9.2 & 0.99 \\
 &  & (4, 365, 3300, 6) & $+0.1$ & OL & 6.8 & 0.9 \\
 &  & (5, 300, 3500, 4) & $+0.2$ & OL & 14 & 0.74 \\
 &  & (5, 365, 3400, 4) & $+0.1$ & OL & 12 & 0.74 \\
 &  & (5, 300, 3500, 6) & $+0.1$ & OL & 11 & 0.93 \\
 &  & (5, 365, 3400, 6) & $+0.1$ & OL & 7.8 & 0.86 \\
 &  & (5, 300, 3400, 10) & $+0.1$ & OL & 7.5 & 1.1 \\
 &  & (5, 365, 3400, 10) & $+0.1$ & OL & 5 & 0.98 \\
 &  & (7, 300, 3600, 10) & $+0.1$ & OL & 11 & 1.2 \\
M31LRN 2015 & 3-5.5 (s), 6-10 (b) & (1, 40, 3800, 6) & $+0.4$ & OL & 37 & 1.4 \\
 &  & (1, 40, 3800, 10) & $+0.3$ & OL & 25 & 2.1 \\
 &  & (2, 20, 4400, 4) & $+0.7$ & R$_{\rm a}$ & 230 & 0.18 \\
 &  & (2, 40, 4000, 10) & $+0.1$ & OL & 34 & 0.96 \\
 &  & (3, 40, 4300, 6) & $+0.1$ & OL & 77 & 0.36 \\
 &  & (3, 40, 4200, 10) & 0 & OL & 74 & 0.61 \\
 &  & (4, 40, 4400, 6) & 0 & OL & 130 & 0.24 \\
 &  & (4, 20, 4900, 10) & $+0.5$ & R$_{\rm a}$ & 150 & 0.2 \\
 &  & (4, 40, 4400, 10) & $-0.1$ & OL & 61 & 0.46 \\
 &  & (5, 40, 4500, 6) & 0 & OL & 210 & 0.26 \\
\hline
\multicolumn{7}{c}{Runs within the uncertainties with minimum half widths} \\
\hline
M101 OT2015-1 & $18\pm1$ & (20-25, 160-365, 5900-7900, 6/10) & $-0.2$ to $-0.1$ & OL & 160-430 & 100-320 \\
AT2015fx & 18-20 & (22-25, 160-300, 6600-8500, 6/10) & $-0.2$ to $-0.1$ & OL & 220-470 & 150-370 \\
AT2021biy & 17-24 & (22-30, 160-300, 7400-9200, 4/6/10) & $-0.1$ & OL & 270-650 & 200-520 \\
SNhunt248 & $30\pm2$ & (40, 365-670, 5600-7700, 4/6/10) & $-0.1$ to 0 & OL & 220-750 & 190-550 \\
AT2018bwo & 11 (s), 12-16 (b) & (5-10, 80-160, 4000-4100, 4) & $+0.6$ to $+1.0$ & OL & 43-120 & 0.35-0.68 \\
 &  & (10-15, 125-240, 4600-4800, 4/10) & $-0.1$ to $+0.2$ & OL & 120-200 & 13-22 \\
 &  & (15-25, 160-450, 5200-7400, 4/6/10) & $-1.1$ to $-0.3$ & OL, R$_{\rm a}$ & 140-670 & 54-490 \\
AT2021blu & $14\pm1$ (s), 13-16 (b) & (13-20, 160-300, 4600-7900, 4/6/10) & $-0.2$ to $+0.2$ & OL & 170-300 & 13-230 \\
 &  & (20-22, 240-365, 5300-6200, 4/6) & $-0.5$ to $-0.4$ & OL, R$_{\rm a}$ & 250-380 & 91-160 \\
AT2020hat & $\lesssim8$ & (2-4, 80, 3700-4000, 4/6/10) & $+0.4$ to $+0.6$ & OL & 22-53 & 0.82-1.2 \\
AT2025abao & $7\pm2$ & (4-10, 240-365, 3300-3700, 4/6/10) & $+0.1$ to $+0.2$ & OL & 4.2-31 & 0.74-1.2 \\
M31LRN 2015 & 3-5.5 (s), 6-10 (b) & (1-4, 20-40, 3800-4900, 4/6/10) & $+0.3$ to $+0.7$ & OL, R$_{\rm a}$ & 25-230 & 0.18-2.1 \\
 &  & (2-5, 40, 4000-4500, 6/10) & $-0.1$ to $+0.1$ & OL & 34-210 & 0.24-0.96 \\
 &  & (10, 40, 9600, 10) & $-1.1$ & R$_{\rm b}$ & 980 & 320 \\
NGC4490-OT2011 & $30\pm10$ & (7-30, 80-300, 4300-14500, 4/6/10) & $-0.6$ to $+1.0$ & n.c. & \nodata & \nodata \\
V838 Mon & $7.5\pm2.5$ & no match & \nodata & \nodata & \nodata & \nodata \\
\enddata
\tablecomments{In the first part, the end point of the first mass
transfer episode of a run lies within the observational uncertainties of
Table~\ref{tab:lrn_progenitors}, and each run is listed. In the second
part, the uncertainties have minimum half widths
$\delta\log T_{\rm eff}=0.05$ and $\delta\log L=0.2$, and each entry
gives the range over the matching runs, with the mass ratios that occur.
Several outcomes mean that all of them occur among those runs. n.c., not
constrained. A donor is given by its mass, its radius and effective
temperature at the onset of RLOF, and the initial mass ratio.
$\Delta\log L$ is its change in luminosity since the onset of RLOF.
$t_{\rm RLOF}$ and $t_{L_2}$ are the times to the end of the episode from
RLOF and from the crossing of the $L_2$ equipotential, where the donor
crosses it before. Outflow through $L_2$ starts before this crossing.
Published masses are from Table~\ref{tab:lrn_progenitors}, from single
star tracks (s) or binary models (b). Outcomes: OL, outer lobe overflow.
R$_{\rm a}$ and R$_{\rm b}$, runaway after and before the donor crosses
$L_2$. The donors are from the
non-conservative calculations. The grid has $Z=0.02$, while the published
masses refer to the metallicity adopted for each progenitor, so the
matching masses can differ at other metallicities.}
\end{deluxetable*}

\begin{deluxetable*}{lllllll}
\tabletypesize{\scriptsize}
\tablewidth{\textwidth}
\tablecaption{Interpolated donors that reproduce the reported positions of the observed progenitors.
\label{tab:lrn_interpolated}}
\tablehead{
\colhead{Event} &
\colhead{Published $M_1$} &
\colhead{Donor $(M_{\rm d},R_{\rm RLOF},T_{\rm eff,RLOF},q)$} &
\colhead{$\Delta\log L$} &
\colhead{Outcome} &
\colhead{$t_{\rm RLOF}$} &
\colhead{$t_{L_2}$} \\
\colhead{} &
\colhead{($M_\odot$)} &
\colhead{($M_\odot$, $R_\odot$, K)} &
\colhead{} &
\colhead{} &
\colhead{(yr)} &
\colhead{(yr)}
}
\startdata
M101 OT2015-1 & $18\pm1$ & (28.584, 350.29, 6600, 4) & $-0.4$ & OL, R$_{\rm a}$ & 490-630 & 240-430 \\
 &  & (24.39, 288.2, 6600, 6) & $-0.2$ & OL, R$_{\rm a}$ & 280-370 & 160-260 \\
 &  & (22.04, 234.0, 6870, 10) & $-0.1$ & OL & 220 & 160 \\
AT2015fx & 18-20 & (28.66, 263.6, 7690, 4) & $-0.3$ & OL, R$_{\rm a}$ & 630-640 & 420-510 \\
 &  & (24.738, 229.80, 7550, 6) & $-0.2$ & OL, R$_{\rm a}$ & 390-440 & 270-330 \\
 &  & (22.49, 195.1, 7710, 10) & $-0.1$ & OL & 280 & 210 \\
AT2021biy & 17-24 & (29.23, 232.5, 8310, 4) & $-0.2$ & OL, R$_{\rm a}$ & 640-680 & 500-520 \\
 &  & (25.73, 212.5, 8070, 6) & $-0.1$ & OL & 450 & 350 \\
 &  & (24.41, 194.2, 8190, 10) & $-0.1$ & OL & 300 & 230 \\
SNhunt248 & $30\pm2$ & (39.47, 447.1, 6910, 10) & 0 & OL & 270 & 230 \\
AT2018bwo & 11 (s), 12-16 (b) & (6.86, 108, 4120, 4) & $+0.8$ & OL & 90 & 0.46 \\
 &  & (9.18, 138, 4380, 6) & $+0.5$ & OL & 95 & 2.4 \\
 &  & (17.486, 190.02, 6330, 10) & $-0.5$ & OL & 170 & 100 \\
AT2021blu & $14\pm1$ (s), 13-16 (b) & (26.895, 317.80, 6690, 4) & $-0.7$ & OL, R$_{\rm a}$ & 540-640 & 300-470 \\
 &  & (23.278, 252.23, 6860, 6) & $-0.5$ & OL, R$_{\rm a}$ & 350-410 & 230-310 \\
 &  & (19.14, 183.0, 7010, 10) & $-0.3$ & OL & 230 & 160 \\
AT2020hat & $\lesssim8$ & (2.02, 84.0, 3700, 4) & $+0.5$ & OL & 45 & 0.83 \\
 &  & (2.40, 83.9, 3760, 6) & $+0.5$ & OL & 41 & 1 \\
 &  & (2.915, 83.80, 3840, 10) & $+0.4$ & OL & 22 & 1.3 \\
AT2025abao & $7\pm2$ & (4.523, 318.2, 3390, 4) & $+0.1$ & OL & 12 & 0.76 \\
 &  & (4.92, 320, 3420, 6) & $+0.1$ & OL & 9.7 & 0.91 \\
 &  & (5.49, 322, 3450, 10) & $+0.1$ & OL & 7.1 & 1.1 \\
M31LRN 2015 & 3-5.5 (s), 6-10 (b) & (1.395, 29.83, 4050, 4) & $+0.4$ & OL, R$_{\rm a}$ & 120-230 & 0.18-0.5 \\
 &  & (2.63, 29.8, 4330, 6) & $+0.3$ & OL, R$_{\rm a}$, R$_{\rm b}$ & 94-230 & 0.15-0.42 \\
 &  & (4.165, 30.86, 4690, 6) & $+0.1$ & OL, R$_{\rm b}$ & 140-250 & 0.25\tablenotemark{a} \\
 &  & (5.271, 35.13, 5240, 6) & $-0.2$ & OL, R$_{\rm b}$ & 210-3400 & 0.26\tablenotemark{a} \\
 &  & (5.74, 37.4, 5560, 10) & $-0.3$ & OL, R$_{\rm b}$ & 72-1400 & 0.38-87 \\
\enddata
\tablenotetext{a}{For the outcomes in which this time is defined. For at least one outcome of the donor it is not.}
\tablecomments{The end point of the first mass transfer episode is
interpolated linearly in $\log M$ and $\log R$ between four neighbouring
runs of the same mass ratio. Listed is, for each mass ratio, the donor
whose interpolated end point is the reported position of
Table~\ref{tab:lrn_progenitors}. The mass and radius are given to the
precision needed to reproduce that position to 0.0005 in
$\log T_{\rm eff}$ and $\log L$. One outcome means that the runs that
carry the interpolation share it. Where a mass ratio has no such donor,
donors between runs of different outcomes are listed, with all outcomes
of those runs. Their end points are set by different stopping conditions,
so they need not correspond to a real track. Their times are given as the
range between the values interpolated separately among the runs of each
outcome. Only solutions at the central position are listed, and
calculated runs already listed in Table~\ref{tab:lrn_matches} are
omitted. A donor is given by its mass, its radius and effective
temperature at the onset of RLOF, and the initial mass ratio.
$\Delta\log L$ is its change in luminosity since the onset of RLOF.
$t_{\rm RLOF}$ and $t_{L_2}$ are the times to the end of the episode from
RLOF and from the crossing of the $L_2$ equipotential, where the donor
crosses it before. Outflow through $L_2$ starts before this crossing.
Published masses are from Table~\ref{tab:lrn_progenitors}, from single
star tracks (s) or binary models (b). Outcomes: OL, outer lobe overflow.
R$_{\rm a}$ and R$_{\rm b}$, runaway after and before the donor crosses
$L_2$. The donors are from the
non-conservative calculations. The grid has $Z=0.02$, while the published
masses refer to the metallicity adopted for each progenitor, so the
matching masses can differ at other metallicities.}
\end{deluxetable*}


\clearpage

\bibliographystyle{aasjournalv7}
\bibliography{qcrit}

\end{document}